\documentclass[conference]{IEEEtran}
\IEEEoverridecommandlockouts

\usepackage{cite}
\usepackage{mathrsfs}
\usepackage{amsmath,amssymb,amsfonts}
\usepackage{graphicx}
\usepackage[caption=false,font=footnotesize]{subfig}
\usepackage[table]{xcolor}
\usepackage{cuted}
\usepackage{algorithm}
\usepackage{algpseudocode}
\usepackage[T1]{fontenc}
\usepackage{microtype}
\usepackage{booktabs}
\usepackage{multirow}
\usepackage{siunitx}
\usepackage{float}

\newcommand{\tr}{\operatorname{tr}}

\newcommand{\best}[1]{%
  \begingroup
  \setlength{\fboxsep}{0.5pt}%
  \fcolorbox{green!55!black}{white}{#1}%
  \endgroup
}

\def\BibTeX{{\rm B\kern-.05em{\sc i\kern-.025em b}
\kern-.08em
T\kern-.1667em\lower.7ex\hbox{E}\kern-.125emX}}
\begin{document}

\title{Energy-Efficient RIS-Assisted User-Centric Cell-Free Massive MIMO: A Game-Theoretic Framework
}

\author{\IEEEauthorblockN{Mohammad Ezaz, Azadeh Vosoughi}
\IEEEauthorblockA{\textit{Department of Electrical \& Computer Engineering, University of Central Florida} \\
smezaz@ucf.edu, azadeh@ucf.edu}
\thanks{Accepted and presented at the 62nd Allerton
Conference on Communication, Control, and Computing,
September 2026.}
}

\maketitle

\begin{abstract}
We investigate energy-efficient resource allocation for a RIS-assisted user-centric (UC) cell-free massive MIMO in downlink under spatially correlated
Rayleigh fading, imperfect CSI, pilot reuse, and maximum ratio precoding at the APs. Using a closed form SINR bound that captures coherent and non-coherent interference, we formulate an energy efficiency (EE) maximization problem over AP-user association and downlink power allocation. To obtain a tractable solution, we first assign pilots through a scalable Primary-AP-based procedure and then develop an alternating optimization framework. The {\it association stage} is modeled as a finite local altruistic game and solved using a Dinkelbach best-response procedure for fixed power allocation, while the {\it power allocation stage} is solved using a Dinkelbach-based successive convex approximation method for fixed AP-user association. Simulation results show that the association game consistently improves EE under both orthogonal and reused pilot settings, and that the final association depends on the initial AP serving sets. The power allocation stage further improves EE mainly by reducing total power consumption while maintaining comparable or higher sum rate. The results also show that RIS-assisted gains depend on the pilot-reuse factor, since the RIS affects both desired and pilot-contaminated links. These findings highlight the importance of jointly considering pilot assignment, AP-user association, and power allocation in RIS-assisted UC cell-free networks.
\end{abstract}

\begin{IEEEkeywords}
RIS, user-centric cell-free massive MIMO, energy efficiency, game theory, pilot contamination. 
\end{IEEEkeywords}

\section{Introduction}
Future wireless networks must provide reliable coverage and high data rates
under stringent energy, hardware, and fronthaul constraints. Cell-free massive
MIMO is a promising architecture for this purpose, and user-centric (UC)
operation improves scalability by serving each user with a selected subset of
access points (APs) rather than all APs~\cite{emilcellfreeBook}. RIS technology
adds another degree of freedom by reconfiguring the propagation environment
without additional active infrastructure~\cite{direnzoRIS}. In UC cell-free
networks, however, the RIS also changes AP-user link strengths, interference
patterns, and the benefit of AP-user association decisions.
These effects are more critical under pilot reuse. When users share pilots,
pilot contamination couples their channel estimates and directly affects the
downlink SINR. Thus, pilot assignment becomes part of resource allocation, not
only channel estimation. Recent work on correlated massive MIMO has shown that
spatial correlation can be exploited in pilot assignment to mitigate pilot
contamination and improve power-control performance~\cite{elyasi}.
Existing RIS-assisted cell-free massive MIMO studies have considered both
analytical characterization and spectral efficiency (SE) maximization \cite{vanchien}\cite{nianjin2023energy}. For example,
\cite{vanchien} derived closed-form uplink and downlink throughput expressions
under spatially correlated channels, while \cite{nianjin2023energy} jointly
optimized AP beamforming and RIS phase shifts and used an unsupervised-learning implementation to reduce online complexity. These works provide important baselines, but {\it they do not focus on pilot contamination-aware AP-user association in UC operation}.
Game theoretic AP-user association has also been studied in  UC cell-free massive
MIMO {\it without RIS-assisted propagation} for sum-SE maximization \cite{wei2022Game}\cite{wei2025game}. 
Closest to our setting, \cite{shi2026marl} studied EE maximization in
RIS-aided UC cell-free massive MIMO through a double layer learning-based framework that
jointly optimizes AP precoding, RIS phase shifts, and AP-user association, albeit with high computational complexity.
{\it Despite these advances, the joint impact of pilot contamination and correlated Rayleigh fading on downlink power allocation and AP-user association in RIS-aided UC cell-free massive MIMO remains largely unexplored. Moreover, scalable and low-complexity algorithms for these design problems are still lacking.}

{\bf Our Contribution}: Motivated by this gap, this paper studies energy-efficient resource allocation in RIS-assisted UC cell-free massive MIMO under spatially correlated Rayleigh fading, imperfect CSI, and pilot reuse. The main contributions are summarized as follows:
\begin{itemize}
\item We formulate a joint AP-user association and downlink power allocation problem based on a closed-form SINR expression that captures pilot contamination as well as coherent and non-coherent interference.
\item We develop a scalable alternating optimization framework that combines game-theoretic AP-user association with Dinkelbach-based downlink power allocation, and quantify the impact of pilot reuse factor on RIS-assisted EE gains through numerical results.
\end{itemize}

\section{System Model}
\begin{figure}[!htbp] \centering 
\includegraphics[width=0.75\columnwidth]{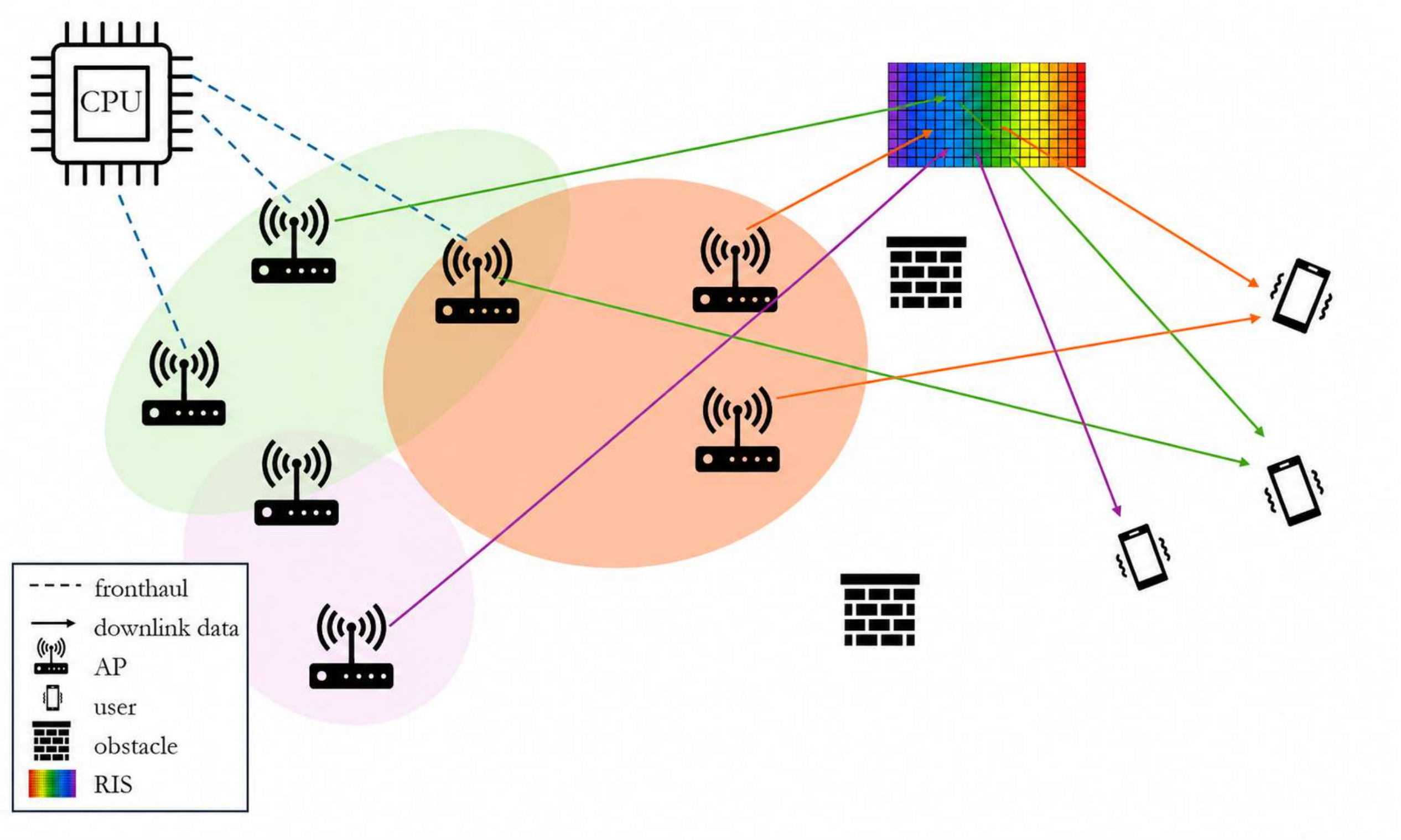} 
\caption{\footnotesize Our system model.} \label{fig:sysmod}
\vspace{-3mm}
\end{figure}

We consider a RIS-assisted UC cell-free massive MIMO network, where $L$ APs, each equipped with $M$ antennas, cooperate with a RIS through a central processing unit (CPU) to serve $K$ single-antenna users, with $K \ll LM$, over a time-frequency coherence block. The RIS is deployed at a fixed location, whereas the APs and users are randomly placed within a finite service area, as illustrated in Fig.~\ref{fig:sysmod}. The RIS comprises $N$ passive reflecting elements, each imposing a controllable phase shift on the incident electromagnetic wave. Accordingly, the RIS reflection matrix is defined as $\boldsymbol{\Theta} = \mathrm{diag}([e^{j\vartheta_{1}},\ldots,e^{j\vartheta_{N}}]^T)$, where $\vartheta_n \in [-\pi,\pi]$ denotes the phase shift introduced by the $n$-th RIS element.
We adopt a standard block-fading model, in which all channels remain unchanged within a coherence block of $\tau_c$ symbols and vary independently from one block to another.
Pilot assignment is coordinated between the CPU and the APs, where each user is assigned a pilot sequence before channel estimation (see Section~\ref{section-III}). 
The CPU coordinates the network operations over error-free fronthaul links, and jointly optimizes the subset of APs assigned to serve each user as well as downlink transmit power $\eta_{lk}$ (see Section~\ref{section-IV}), such that the system EE is maximized. In particular, the CPU determines the set of APs serving user $k$, denoted by $\mathscr{L}_k \subseteq \{1,\ldots,L\}$, and the set of users served by AP $l$, represented by $\mathscr{K}_l \triangleq \{k \mid l \in \mathscr{L}_k\}$.
Since the scope of this work is downlink transmission, the uplink data phase is not considered. Each coherence block is divided into an uplink training phase and a downlink data transmission phase. During uplink training, all users simultaneously transmit pilot sequences of length $\tau_p$. Since $\tau_p$ is fixed, pilot reuse is unavoidable when $K>\tau_p$, and the received pilots are used by each AP to estimate the channels of its serving users.
The remaining $\tau_d=\tau_c-\tau_p$ symbols are allocated to downlink data transmission, during which each AP uses TDD channel reciprocity to form precoding vectors from the uplink channel estimates and serves its users with optimized $\eta_{lk}$ subject to a per-AP power constraint \( \sum_{k \in \mathscr{K}_l} \eta_{lk} \leq \varrho_{\max}\), where $\varrho_{\max}$ denotes the per-AP power budget.
\subsection{AP-User, AP-RIS, and RIS-User Channel Models}\label{section-II-A}
Within each coherence block, the direct channel from user $k$ to AP $l$ is modeled as
$\mathbf{f}_{lk}\in\mathbb{C}^{M}\sim \mathcal{CN}(\mathbf{0},\mathbf{R}_{f_{lk}})$.
The RIS-to-AP $l$  channel is given by
$\mathbf{H}_{l}=\boldsymbol{\Gamma}_{l}^{1/2}\tilde{\mathbf{H}}_{l}\boldsymbol{\Delta}_{l}^{1/2}\in\mathbb{C}^{N\times M}$,
where the entries of $\tilde{\mathbf{H}}_{l}$ are i.i.d. $\mathcal{CN}(0,1)$. The RIS-to-user $k$ channel is modeled as
$\mathbf{g}_{k}\in\mathbb{C}^{N}\sim \mathcal{CN}(\mathbf{0},\mathbf{R}_{g_k})$.
The random quantities $\tilde{\mathbf{H}}_{l}$, $\mathbf{f}_{lk}$, and $\mathbf{g}_k$ are mutually independent across all AP and user indices. Hence, the effective uplink channel from user $k$ to AP $l$, including the RIS-assisted path, is
$\mathbf{u}_{lk}=\mathbf{f}_{lk}+\mathbf{H}_{l}^{H}\boldsymbol{\Theta}\mathbf{g}_{k}.$
The matrices $\mathbf{R}_{f_{lk}}$ and $\boldsymbol{\Delta}_{l}$ describe the spatial correlation across the antennas of AP $l$. Following~\cite{vanchien}, we set $\mathbf{R}_{f_{lk}}=\beta_{lk}\boldsymbol{\Delta}_{l}$, where $\beta_{lk}$ is the large-scale fading coefficient and $\boldsymbol{\Delta}_{l}$ is determined by the AP array geometry and local scattering model~\cite{emilcellfreeBook}. Assuming all APs employ the same antenna structure, we use $\boldsymbol{\Delta}_{l}=\boldsymbol{\Delta}$ for all $l$.
The matrices $\boldsymbol{\Gamma}_{l}$ and $\mathbf{R}_{g_k}$ capture the spatial correlation among the RIS elements. Following~\cite{emilRIS}, we adopt the isotropic half-space scattering model and write
$\boldsymbol{\Gamma}_{l}=\hat{\beta}_{l}\mathbf{R}$ and
$\mathbf{R}_{g_k}=\tilde{\beta}_{k}\mathbf{R}$,
where $\hat{\beta}_{l}$ and $\tilde{\beta}_{k}$ are large-scale fading coefficients. The $(m,n)$-th element of $\mathbf{R}$ is
$
    [\mathbf{R}]_{mn}
    =
    \operatorname{sinc}\!\left(
    \frac{2\|\mathbf{q}_{m}-\mathbf{q}_{n}\|}{\lambda}
    \right),
    \quad
    \operatorname{sinc}(x)=\frac{\sin(\pi x)}{\pi x}.
$
The RIS is arranged as a rectangular array with $N_H$ and $N_V$ elements along the horizontal and vertical axes, respectively, with spacings $d_H$ and $d_V$. The position of the $n$-th RIS element is
$\mathbf{q}_{n}=[i_n d_H,\;j_n d_V]^T$,
where $i_n=\operatorname{mod}(n-1,N_H)$, $j_n=\lfloor(n-1)/N_H\rfloor$, and $\lambda$ is the carrier wavelength.
\subsection{Statistical Modeling of the Cascaded Channel}\label{section-II-B}
The effective downlink SINR derivation relies on the second- and fourth-order moments of the cascaded channel $\mathbf{u}_{lk}$. This section summarizes the required statistical identities for a given RIS phase-shift matrix $\boldsymbol{\Theta}$ and spatial correlation matrices $\mathbf{R}_{f_{lk}}$, $\boldsymbol{\Gamma}_{l}$, and $\mathbf{R}_{g_k}$. Detailed proofs are omitted due to space limitations. Let $\mathbf{A},\mathbf{B}\in\mathbb{C}^{M\times M}$ and $\mathbf{P},\mathbf{Q}\in\mathbb{C}^{N\times N}$ be arbitrary matrices, and define
$\mathbf{\Xi}_{k}=\boldsymbol{\Theta}\mathbf{R}_{g_k}\boldsymbol{\Theta}^{H}$,
$\chi\triangleq\tr(\boldsymbol{\Theta}\mathbf{R}\boldsymbol{\Theta}^{H}\mathbf{R})$, and
$\iota\triangleq\tr((\boldsymbol{\Theta}\mathbf{R}\boldsymbol{\Theta}^{H}\mathbf{R})^2)$.\\
\noindent\textbf{Lemma 1.} The following identities hold:
{\footnotesize
\begin{align*}
&\xi_l(\mathbf{P}, \mathbf{A}, \mathbf{B}, \mathbf{Q}) 
\triangleq \mathbb{E}\left[
\mathrm{tr}(\mathbf{P} \mathbf{H}_l \mathbf{A} \mathbf{H}_l^H)\, 
\mathrm{tr}(\mathbf{H}_l \mathbf{B} \mathbf{H}_l^H \mathbf{Q})
\right] =
\nonumber\\   
&\mathrm{tr}(\mathbf{P} \boldsymbol{\Gamma}_{l})\,
\mathrm{tr}(\mathbf{A} \boldsymbol{\Delta}) 
\mathrm{tr}(\mathbf{Q} \boldsymbol{\Gamma}_{l})\,
\mathrm{tr}(\mathbf{B} \boldsymbol{\Delta})
+
\mathrm{tr}\!\left(
\mathbf{P} \boldsymbol{\Gamma}_{l}\,
\mathbf{Q}\boldsymbol{\Gamma}_{l}
\right)\,
\mathrm{tr}(\mathbf{A} \boldsymbol{\Delta} \mathbf{B} \boldsymbol{\Delta}). \nonumber \\
&\upsilon_{lk}(\mathbf{A}) 
\triangleq \mathbb{E}\big[|\mathbf{g}_k^H\boldsymbol{\Theta}^H\mathbf{H}_l \mathbf{A} \mathbf{H}_l^H\boldsymbol{\Theta}\mathbf{g}_k|^2\big]
=
\xi_l(\mathbf{\Xi}_{k},\mathbf{A},\mathbf{A}^H,\mathbf{\Xi}_{k}) \nonumber \\
&+
\hat{\beta}_l^2 \tilde{\beta}_k^2 \big[ \tr(\mathbf{A} \boldsymbol{\Delta}) \tr(\mathbf{A}^H \boldsymbol{\Delta}) \iota + \tr(\boldsymbol{\Delta} \mathbf{A} \boldsymbol{\Delta} \mathbf{A}^H) \chi^2 \big]. \nonumber
\end{align*}}
\noindent\textbf{Lemma 2.} The second-order moments of $\mathbf{u}_{lk}$ are
{\footnotesize
\begin{align*}
\mathbb{E}[{\mathbf{u}}_{lk} {\mathbf{u}}_{lk}^H] &={\mathbf{R}}_{{u}_{lk}} \triangleq \mathbf{R}_{f_{lk}}  
+ \hat{\beta}_l \tilde{\beta}_k \chi \boldsymbol{\Delta} \\
\mathbb{E}[{\mathbf{u}}_{lk} {\mathbf{u}}_{lk'}^H] &= 0 , \quad k \neq k' \nonumber \\ 
\mathbb{E}[{\mathbf{u}}_{lk} {\mathbf{u}}_{mk}^H] &= 0 , \quad l \neq m, \label{ulkumk} \quad
\mathbb{E}[{\mathbf{u}}_{lk} {\mathbf{u}}_{mk'}^H] = 0 , \quad l \neq m, \, k \neq k'.
\end{align*}}
\noindent\textbf{Lemma 3.} The fourth-order moment of $\mathbf{u}_{lk}$ is
{\footnotesize
\begin{equation*}\label{eq:zeta_k_A}
    \begin{aligned}
        &\zeta_{lk}(\mathbf{A})
        \triangleq \mathbb{E}\!\left[\left|\mathbf{u}_{lk}^{H}\mathbf{A}\mathbf{u}_{lk}\right|^2\right]
        =
        \upsilon_{lk}(\mathbf{A}) + \tr(\mathbf{R}_{f_{lk}}\mathbf{A})\tr(\mathbf{R}_{f_{lk}}\mathbf{A}^{H})
        + \\ &\tr(\mathbf{R}_{f_{lk}}\mathbf{A}\mathbf{R}_{f_{lk}}\mathbf{A}^{H})
        +
        \Big[
        \tr(\mathbf{A}\mathbf{R}_{f_{lk}}\mathbf{A}^{H}\mathbf{\Delta})
        +\tr(\mathbf{A}^{H}\mathbf{R}_{f_{lk}}\mathbf{A}\mathbf{\Delta}) + \\ &\tr(\mathbf{R}_{f_{lk}}\mathbf{A})\tr(\mathbf{A}^{H}\mathbf{\Delta})
        +\tr(\mathbf{R}_{f_{lk}}\mathbf{A}^{H})\tr(\mathbf{A}\mathbf{\Delta})
        \Big] \hat{\beta}_l \, \tilde{\beta}_k \, \chi.
    \end{aligned}
\end{equation*}
}
\subsection{Uplink Training and Channel Estimation}\label{section-II-C}

We assume that $\tau_p$ mutually orthogonal pilot sequences
$\{\boldsymbol{\psi}_t\}_{t=1}^{\tau_p}$ are available, where
$\boldsymbol{\psi}_t\in\mathbb{C}^{\tau_p}$,
$\|\boldsymbol{\psi}_t\|^2=\tau_p$, and
$\boldsymbol{\psi}_t^H\boldsymbol{\psi}_{t'}=0$ for $t\neq t'$.
Let $\mathscr{P}_t\subset\{1,\ldots,K\}$ denote the set of users assigned to pilot $t$ (see Section~\ref{section-III}), so that $\mathscr{P}_{t_k}$ contains all users sharing the pilot of user $k$.
During uplink training, the signal received at AP $l$ is
\(
\mathbf{Y}_l
= \sum_{i=1}^K \sqrt{p_i}\, \mathbf{u}_{li}\, \boldsymbol{\psi}_{t_i}^H
+ \mathbf{N}_l,
\)
where $p_i$ is the pilot transmit power of user $i$, $t_i$ is its pilot index, and the entries of $\mathbf{N}_l$ are i.i.d. $\mathcal{CN}(0,\sigma_{ul}^2)$, with $\sigma_{ul}^2$ denoting the uplink noise power. By correlating $\mathbf{Y}_l$ with pilot $\boldsymbol{\psi}_t$, AP $l$ obtains: 
{\footnotesize
\(
\mathbf{y}_{lt}
= \frac{1}{\sqrt{\tau_p}} \mathbf{Y}_l \boldsymbol{\psi}_t
= \sum_{i \in \mathscr{P}_t} \sqrt{p_i \tau_p}\, \mathbf{u}_{li}
+ \mathbf{n}_{lt},
\)}
where
$\mathbf{n}_{lt} = \frac{1}{\sqrt{\tau_p}} \mathbf{N}_l \boldsymbol{\psi}_t
\sim \mathcal{CN}(\mathbf{0}, \sigma_{ul}^2 \mathbf{I}_M)$.
AP $l$ then calculates the MMSE estimate of $\mathbf{u}_{lk}$ based on $\mathbf{y}_{lt}$ for users $k \in \mathscr{K}_l$.
{\footnotesize
\begin{align}
&\hat{\mathbf{u}}_{lk}
= \mathbf{W}_{lk} \mathbf{y}_{lt}, \quad
\mathbf{W}_{lk}
= \sqrt{p_k \tau_p}\, \mathbf{R}_{u_{lk}}\,
\boldsymbol{\Omega}_{lt}^{-1}, \\
&\boldsymbol{\Omega}_{lt}
= \sum_{i \in \mathscr{P}_t} p_i \tau_p\, \mathbf{R}_{u_{li}}
+ \sigma_{ul}^2 \mathbf{I}_M. \label{eq:Omega}
\end{align}}
The estimation error
$\tilde{\mathbf{u}}_{lk}=\mathbf{u}_{lk}-\hat{\mathbf{u}}_{lk}$
is uncorrelated with $\hat{\mathbf{u}}_{lk}$, and the covariance matrices of the estimate and error are
\(
\mathbf{R}_{\hat{u}_{lk}}
= p_k \tau_p\, \mathbf{R}_{u_{lk}}\,
   \boldsymbol{\Omega}_{lt}^{-1}\, \mathbf{R}_{u_{lk}},
\
\mathbf{C}_{lk}
= \mathbf{R}_{u_{lk}} - \mathbf{R}_{\hat{u}_{lk}}.
\)
\subsection{Downlink Data Transmission and Energy Efficiency}\label{section-II-D}
Let $\varsigma_k$ be the data symbol intended for user $k$, where
$\mathbb{E}[|\varsigma_k|^2]=1$. AP $l$ employs the precoding vector
$\mathbf{w}_{lk}\in\mathbb{C}^{M}$ for user $k$. With maximum ratio
precoding,
\(
  \mathbf{w}_{lk}
  = \frac{\hat{\mathbf{u}}_{lk}}{\sqrt{\mu_{lk}}},
  \qquad
  \mu_{lk}
  = \mathbb{E}[\|\hat{\mathbf{u}}_{lk}\|^2]
  = \operatorname{tr}\!\left( p_k \tau_p\, \mathbf{R}_{u_{lk}}\,
   \boldsymbol{\Omega}_{lt}^{-1}\, \mathbf{R}_{u_{lk}}\right).
\)
The transmitted signal from AP $l$ is
\(
  \mathbf{x}_l
  = \sum_{k \in \mathscr{K}_l} \sqrt{\eta_{lk}}\, \mathbf{w}_{lk} \varsigma_k,
\)
with $\eta_{lk}\geq 0$. 
Assuming that users rely only on statistical CSI, the received signal at user $k$ can be decomposed as
{\footnotesize
\begin{align}
  r_k
  =& \sum_{l = 1}^L \mathbf{u}_{lk}^H \mathbf{x}_l + z_k 
  = 
  \underbrace{
    \sum_{l \in \mathscr{L}_k}
      \sqrt{\eta_{lk}}\,
      \mathbb{E}[\mathbf{u}_{lk}^H \mathbf{w}_{lk}]\, \varsigma_k
  }_{\mathrm{DS}_k}
  \nonumber\\
  &\quad+
  \underbrace{
    \sum_{l \in \mathscr{L}_k}
      \sqrt{\eta_{lk}}\,
      \big(
        \mathbf{u}_{lk}^H \mathbf{w}_{lk}
        - \mathbb{E}[\mathbf{u}_{lk}^H \mathbf{w}_{lk}]
      \big) \varsigma_k
  }_{\mathrm{UU}_k}
  \nonumber\\
  &\quad+
  \sum_{k' \neq k}
  \underbrace{
    \sum_{l \in \mathscr{L}_{k'}}
      \sqrt{\eta_{lk'}}\,
      \mathbf{u}_{lk}^H \mathbf{w}_{lk'} \varsigma_{k'}
  }_{\mathrm{I}_{kk'}}
  + z_k ,
  \label{eq: rk}
\end{align}
}
where $z_k\sim\mathcal{CN}(0,\sigma_{dl}^2)$ is the downlink AWGN.
In \eqref{eq: rk}, $\mathrm{DS}_k$ is the desired signal,
$\mathrm{UU}_k$ captures the user uncertainty caused by channel
randomness around its mean, and $\mathrm{I}_{kk'}$ denotes the
interference from user $k'$, including both coherent and non-coherent
components. This decomposition follows the statistical-CSI downlink
formulation in our preliminary work~\cite{meICC}.
The resulting effective SINR is restated below for completeness and is
used as the analytical basis for the proposed power and AP-user association
optimization.\\
\noindent\textbf{Theorem 1.}
Let $\gamma_k$ denote the effective downlink SINR of user $k$ obtained from the signal decomposition in~\eqref{eq: rk}. Then
{\footnotesize
\begin{align}
  \gamma_k
  &= \frac{d_k^2}{\Psi_k}
  = \frac{|\mathrm{DS}_k|^2}{
      \mathbb{E}\bigl[|\mathrm{UU}_k|^2\bigr]
      + \sum_{k' \neq k} \mathbb{E}\bigl[|\mathrm{I}_{kk'}|^2\bigr]
      + \sigma_{dl}^2},
  \label{gamma_k}
\end{align}}
where
$
|\mathrm{DS}_k|^2
  =
  \left(
      \sum_{l \in \mathscr{L}_k}
        \sqrt{\eta_{lk}\mu_{lk}}
  \right)^2.
$
The aggregate interference from the remaining users can be separated into coherent and non-coherent parts as
{\footnotesize
\[
\sum_{k'\neq k}\mathbb{E}\bigl[|\mathrm{I}_{kk'}|^2\bigr]
=
\sum_{k'\in\mathscr{P}_{t_k}\setminus\{k\}}
\mathbb{E}\bigl[|\mathrm{CI}_{kk'}|^2\bigr]
+
\sum_{k'\notin\mathscr{P}_{t_k}}
\mathbb{E}\bigl[|\mathrm{NI}_{kk'}|^2\bigr].
\]}
Here, $\mathrm{CI}_{kk'}$ corresponds to the coherent interference caused by users sharing the same pilot as user $k$, while $\mathrm{NI}_{kk'}$ denotes the non-coherent interference from users assigned to different pilots. The terms
$\mathbb{E}[|\mathrm{UU}_k|^2]$,
$\mathbb{E}[|\mathrm{CI}_{kk'}|^2]$, and
$\mathbb{E}[|\mathrm{NI}_{kk'}|^2]$
are given in~\eqref{eq:UUk}--\eqref{eq:NIkk'}, respectively. For compactness, we define
\(
a_{lk}\triangleq \tr(\mathbf{W}_{lk}\boldsymbol{\Delta}),\
b_{lk}\triangleq \tr(\boldsymbol{\Delta}\mathbf{W}_{lk}\boldsymbol{\Delta}\mathbf{W}_{lk}^H),
\
c_{lk'|k}\triangleq \tr(\mathbf{W}_{lk'}^H\mathbf{R}_{u_{lk}}\mathbf{W}_{lk'}).
\)\\
The proof follows from the use-and-then-forget (UatF) bound, the MMSE estimate in~\eqref{eq:Omega}, and the statistical identities in Lemmas~1--3, and is omitted due to space limitations.
\begin{figure*}
{\footnotesize
\begin{align}
&\mathbb{E}\!\left[|\mathrm{UU}_k|^2\right]
\!\!=\!\!
\sum_{l \in \mathscr{L}_k}
\sum_{\substack{m \in \mathscr{L}_k\\ m \neq l}}
\sqrt{\frac{\eta_{lk}\eta_{mk}}{\mu_{lk}\mu_{mk}}}
\Bigg\{
p_k\tau_p
\Big(\beta_{lk} a_{lk} + \hat{\beta}_l\tilde{\beta}_k a_{lk}\chi\Big)
\Big(\beta_{mk} a_{mk}^* + \hat{\beta}_m\tilde{\beta}_k a_{mk}^*\chi\Big)
+ \sum_{i \in \mathscr{P}_{t_k}} p_i\tau_p\,
\hat{\beta}_l\hat{\beta}_m\tilde{\beta}_k\tilde{\beta}_i\,
a_{lk} a_{mk}^*\,\iota
-\mu_{lk}\mu_{mk}
\Bigg\}
\nonumber\\
&+
\sum_{l \in \mathscr{L}_k}\frac{\eta_{lk}}{\mu_{lk}}
\Bigg\{
p_k\tau_p\,\zeta_{lk}(\mathbf{W}_{lk})
+ c_{lk|k}\sigma_{ul}^2
-\mu_{lk}^2
+\sum_{i \in \mathscr{P}_{t_k}\setminus\{k\}} p_i\tau_p
\Big[
\beta_{lk}\hat{\beta}_l\tilde{\beta}_i b_{lk} \chi 
+ \beta_{lk}\beta_{li}\, b_{lk}
+ \hat{\beta}_l^2\tilde{\beta}_k\tilde{\beta}_i\,(|a_{lk}|^2\,\iota
+ b_{lk}\chi^2)
\Big]
\Bigg\}
\label{eq:UUk}
\end{align}}
\hrule
\end{figure*}
\begin{figure*}
{\footnotesize
\vspace{-3mm}
\begin{align}
&\mathbb{E}\!\left[|\mathrm{CI}_{kk'}|^2\right]
\!\!=\!\!
\sum_{l \in \mathscr{L}_{k'}}
\sum_{\substack{m \in \mathscr{L}_{k'}\\ m\neq l}}
\sqrt{\frac{\eta_{lk'}\eta_{mk'}}{\mu_{lk'}\mu_{mk'}}}
\Bigg\{
p_k\tau_p
\Big(\beta_{lk} a_{lk'} + \hat{\beta}_l\tilde{\beta}_k a_{lk'} \chi\Big)
\Big(\beta_{mk} a_{mk'}^{*} + \hat{\beta}_m\tilde{\beta}_k a_{mk'}^{*} \chi\Big)
+\!\!\!\! \sum_{i \in \mathscr{P}_{t_{k'}}} \!\!\!\! p_i\tau_p\,
\hat{\beta}_l\hat{\beta}_m\tilde{\beta}_k\tilde{\beta}_i\,
a_{lk'} a_{mk'}^{*}\,\iota
\Bigg\}
\label{eq:CIkk'}\\
&\!\!+\!\!
\sum_{l \in \mathscr{L}_{k'}} \frac{\eta_{lk'}}{\mu_{lk'}}
\Bigg\{
p_k\tau_p\,\zeta_{lk}(\mathbf{W}_{lk'})
+ c_{lk'|k}\,\sigma_{ul}^2
+ \sum_{i \in \mathscr{P}_{t_{k'}} \setminus \{k\}} p_i\tau_p
\Big[
\beta_{lk}\hat{\beta}_l\tilde{\beta}_i b_{lk'} \chi
+ \beta_{li}\hat{\beta}_l\tilde{\beta}_k b_{lk'} \chi
+ \beta_{lk}\beta_{li}\, b_{lk'}
+ \hat{\beta}_l^2\tilde{\beta}_k\tilde{\beta}_i\,(|a_{lk'}|^2\,\iota
+ b_{lk'} \chi^2 ) 
\Big]
\Bigg\}\nonumber
\end{align}}
\hrule
\end{figure*}
\begin{figure*}
{\footnotesize
\vspace{-3mm}
\begin{align}
&\mathbb{E}\!\left[|\mathrm{NI}_{kk'}|^2\right]
=
\sum_{l \in \mathscr{L}_{k'}}
\sum_{\substack{m \in \mathscr{L}_{k'}\\ m\neq l}}
\sqrt{\frac{\eta_{lk'}\eta_{mk'}}{\mu_{lk'}\mu_{mk'}}}
\Bigg\{
\sum_{i\in\mathscr{P}_{t_{k'}}} p_i \tau_p\,
\hat{\beta}_l \hat{\beta}_m \tilde{\beta}_k \tilde{\beta}_i\,
a_{lk'} a_{mk'}^*\,\iota
\Bigg\}
+
\sum_{l \in \mathscr{L}_{k'}} \frac{\eta_{lk'}}{\mu_{lk'}}
\Bigg\{
c_{lk'|k}\,\sigma_{ul}^2  \nonumber\\
&+
\sum_{i \in \mathscr{P}_{t_{k'}}} p_i \tau_p
\Big[
\beta_{lk}\hat{\beta}_l\tilde{\beta}_i  b_{lk'} \chi
+
\beta_{li}\hat{\beta}_l\tilde{\beta}_k  b_{lk'} \chi
+
\beta_{lk}\beta_{li}\, b_{lk'}
+
\hat{\beta}_l^2 \tilde{\beta}_k \tilde{\beta}_i\,(|a_{lk'}|^2\,\iota
+
b_{lk'} \chi^2) 
\Big]
\Bigg\}
\label{eq:NIkk'}
\end{align}}
\hrule
\end{figure*}
The achievable downlink spectral efficiency of user $k$ is lower bounded as
\(
\mathrm{SE}_k
=
\frac{\tau_d}{\tau_c}\log_2(1+\gamma_k)
\quad \text{bits/s/Hz}.
\)\\
\noindent\textbf{Energy Efficiency.}
The system EE, in bits/Joule, is defined as
{\footnotesize
\begin{equation}\label{eq:EE}
    \mathrm{EE}
    = \frac{B \sum_{k=1}^K \mathrm{SE}_k}{P_{\mathrm{T}}},
\end{equation}}
where $B$ is the system bandwidth and $\mathrm{SE}_k$ is the achievable spectral efficiency of user $k$. The total power consumption, including the APs, CPU, RIS, and fronthaul signaling, is modeled as
{\footnotesize
\begin{equation}\label{eq:PT}
    P_{\mathrm{T}}
    = \sum_{l = 1}^L \delta_l P_{\mathrm{tx},l}
      + P_c \sum_{l = 1}^L \delta_l
      + P_{\mathrm{RIS}}
      + B E_{\mathrm{p}} \sum_{k=1}^K |\mathscr{L}_k|\, \mathrm{SE}_k .
\end{equation}}
Here, $\delta_l\in\{0,1\}$ is the AP activity indicator, with $\delta_l=1$ if $|\mathscr{K}_l|>0$ and $\delta_l=0$ otherwise. The average transmit power consumed by AP $l$ is
\(
P_{\mathrm{tx},l}
=
\frac{\tau_d}{\tau_c \varepsilon_{\mathrm{PA}}}
\sum_{i\in\mathscr{K}_l}\eta_{li},
\)
where $\varepsilon_{\mathrm{PA}}$ denotes the power amplifier efficiency. The parameters $P_c$ and $P_{\mathrm{RIS}}$ represent the per-AP circuit power and the static RIS power consumption, respectively. Finally, $E_{\mathrm{p}}$ is the energy required to transfer one information bit from the CPU to the APs over the error-free fronthaul links~\cite{ngoenergy}.
{\bf Remark}: Let $\mathscr{L}\triangleq\{\mathscr{L}_k\}_{k=1}^{K}$ and $\boldsymbol{\eta}\triangleq\{\eta_{lk}\}_{l=1,k=1}^{L,K}$, respectively, denote the collection of serving AP sets and the downlink power coefficients. Equations \eqref{gamma_k}-\eqref{eq:PT} show that the EE is a function of both $\mathscr{L}$ and $\boldsymbol{\eta}$. For a given pilot assignment, $\mathscr{L}$ determines which APs contribute to the desired signal, user
uncertainty, coherent, and non-coherent interference terms in
\eqref{gamma_k}, and also determine the AP activity indicators and fronthaul load in \eqref{eq:PT}. The coefficients $\boldsymbol{\eta}$ control the strength of the desired and interfering signals, while also affecting the transmit power term in \eqref{eq:PT}. Hence, optimizing $\mathscr{L}$ and
$\boldsymbol{\eta}$ is essential for balancing sum-rate improvement and power
consumption. Motivated by this coupling, we first specify the pilot assignment
procedure in Section \ref{section-III} and then formulate the EE maximization problem over
$\mathscr{L}$ and $\boldsymbol{\eta}$ in Section~\ref{section-IV}.
\section{Pilot Assignment}
\label{section-III}
Our pilot assignment procedure follows the scalable initial-access and pilot
assignment framework in~\cite{bjornsonPA}, adapted to the considered
RIS-assisted UC cell-free setting. It consists of two steps. First, the CPU
selects a Primary AP for each user. Second, the corresponding Primary AP assigns a pilot index to that user.

\textit{Step (1): Primary AP selection.}
Let $\mathscr{K}_l^{\mathrm{M}}$ denote the set of users for which AP $l$ acts
as the Primary AP. To avoid pilot collisions at each Primary AP, AP $l$ can be
the Primary AP of at most one user per pilot sequence. Hence, each AP can serve as the Primary AP for at most $\tau_p$ users. At network initialization, the CPU processes the users sequentially. For each user $k$, the CPU selects the strongest AP $l_k^\star$ that still has at least one unused pilot available for Primary-AP assignment. Specifically, $l_k^\star
=
\arg\max_{l:\,|\mathscr{K}_l^{\mathrm{M}}|<\tau_p}
\mathrm{tr}(\mathbf{R}_{u_{lk}}).$
The condition $|\mathscr{K}_l^{\mathrm{M}}|<\tau_p$ means that AP $l$ has not
yet used all $\tau_p$ orthogonal pilots for its Primary-AP users. Therefore, if
the strongest AP for user $k$ has no unused pilot left, the CPU selects the next strongest AP that satisfies this condition. This guarantees that each user is assigned a Primary AP.

\textit{Step (2): Pilot selection at the Primary AP.}
The Primary AP then assigns user $k$ one of its unused pilots. Since
$l_k^\star$ can still accommodate user $k$, at least one pilot is available at
this AP. The pilot index is selected as the locally least contaminated unused
pilot: 
{\footnotesize
\begin{equation}
t_k
=
\arg\min_{\substack{t\in\{1,\ldots,\tau_p\}\\
\sum_{i\in\mathscr{K}_{l_k^\star}^{\mathrm{M}}}\mathbf{1}\{t_i=t\}=0}}
\mathrm{tr}\!\left(\mathbf{\Omega}_{l_k^\star t}\right),
\label{eq:pilot_choice}
\end{equation}}
where $\mathbf{\Omega}_{lt}$ is defined in \eqref{eq:Omega}, and
$\mathbf{1}\{t_i=t\}$ equals one if user $i$ uses $\psi_t$ and zero otherwise.
The assigned pilot sequence is therefore $\boldsymbol{\psi}_{t_k}$. After this
step, user $k$ is added to $\mathscr{K}_{l_k^\star}^{\mathrm{M}}$, and the pilot assignment becomes fixed for the subsequent EE maximization over
$\mathscr{L}$ and $\boldsymbol{\eta}$.
\section{Problem Formulation and Proposed Solution}\label{section-IV}
 Given the pilot assignment, the joint optimization problem of $\boldsymbol{\eta},\,\mathscr{L}$ is formulated as
{\footnotesize
\begin{align}\label{eq:P0}
\mathcal{P}_0&:\quad
\underset{\boldsymbol{\eta},\,\mathscr{L}}{\operatorname{maximize}}
\quad
 \mathrm{EE}(\boldsymbol{\eta},\mathscr{L}) \\
\operatorname{s.t.}\quad
 (\mathcal{C}_1)&: \  \sum_{k\in\mathscr{K}_l} \eta_{lk} \leq \varrho_{\max},
\qquad l=1,\ldots,L \nonumber  \\
 (\mathcal{C}_2)&: \ \eta_{lk}\geq 0,
\qquad l=1,\ldots,L,\quad k=1,\ldots,K \nonumber \\
(\mathcal{C}_3)&: \ \gamma_k(\boldsymbol{\eta},\mathscr{L}) \geq \Gamma_k^{\min},
\qquad k=1,\ldots,K. \nonumber
\end{align}
}
where $\Gamma_k^{\min}$ denotes the minimum SINR requirement of user $k$.
Note that $\mathcal{P}_0$ in \eqref{eq:P0} is not convex in $\boldsymbol{\eta},\,\mathscr{L}$. Hence,
 we adopt an alternating optimization
 (AO) framework~\cite{razaviyaynAO}, where $\mathscr{L}$ and $\boldsymbol{\eta}$
  are updated in two successive stages, allowing us to find a local optimum. For a fixed $\boldsymbol{\eta}$, $\mathscr{L}$ is optimized over finite admissible serving sets and then for the fixed $\mathscr{L}$,  $\boldsymbol{\eta}$ is optimized while  enforcing constraints $(\mathcal{C}_1),(\mathcal{C}_2)
,(\mathcal{C}_3)$. The two subproblems at $i$th iteration are
{\footnotesize
\begin{align}\label{eq:P2}
&\mathcal{P}_1:\quad
\mathscr{L}^{(i+1)} =\underset{{\mathscr{L}}}{\operatorname{arg \ max}}
\quad
\mathrm{EE}(\boldsymbol{\eta}^{(i)},\mathscr{L}) \\
&\mathcal{P}_2:\quad
\boldsymbol{\eta}^{(i+1)} =\underset{\boldsymbol{\eta}}{\operatorname{arg \ max}}
\quad
\mathrm{EE}(\boldsymbol{\eta},\mathscr{L}^{(i+1)}) \nonumber \\ 
&\operatorname{s.t.}\quad
 (\mathcal{C}_1),\ (\mathcal{C}_2)
,\ (\mathcal{C}_3). \nonumber
\end{align}
}
The two stages are repeated until the solutions
converge.
\subsection{Solving $\mathcal{P}_1$ in \eqref{eq:P2}}\label{section-IV-A}
\paragraph{Game-theoretic association optimization}
We solve $\mathcal{P}_1$ in \eqref{eq:P2} at $i$th AO iteration by fixing the
downlink power coefficients, $\boldsymbol{\eta}^{(i)}=\boldsymbol{\eta}$.
Since the EE objective in \eqref{eq:EE} is fractional, we use an iterative
Dinkelbach procedure indexed by $j$ to obtain a sequence of subtractive
objectives. At the $j$th Dinkelbach iteration, the parameter $\alpha^{(j)}$ is
kept fixed while $\mathscr{L}$ is updated through the inner game-theoretic association optimization. After the inner $\mathscr{L}$ converges, $\alpha^{(j)}$ is updated from the
resulting $ \mathrm{SE}_k(\mathscr{L})$ and $P_{\mathrm{T}}(\mathscr{L})$. Thus, $\mathcal{P}_1$ becomes
{\footnotesize
\begin{align}\label{eq: Phi}
\underset{\mathscr{L}}{\operatorname{maximize}}
\quad
\Phi_{\alpha}(\mathscr{L})
=
B \sum_{k=1}^{K} \mathrm{SE}_k(\mathscr{L})
-
\alpha^{(j)} P_{\mathrm{T}}(\mathscr{L})
\end{align}
}
For each user $k$, let
$\mathscr{A}_k$ denote a finite set of admissible association actions, where
each action is a nonempty AP set
\(    \mathscr{A}_k
    \subseteq
    2^{\{1,\ldots,L\}}\setminus\{\emptyset\}.
\)
This definition does not impose a specific construction on $\mathscr{A}_k$.
Therefore, the proposed game can be applied with different action set
initializations, as discussed later.
To define {\it local interactions}, let
\(
    \bar{\mathscr{L}}_k
    \triangleq
    \bigcup_{\mathcal{S}\in\mathscr{A}_k}. \ \mathcal{S}
\)
denotes the set of APs that may appear in at least one admissible action of user
$k$. The neighbor set of user $k$ is then defined as
{\footnotesize
\begin{equation}\label{eq:Nk}
    \mathscr{N}_k
    =
    \left\{
    k' \neq k
    \,\middle|\,
    \bar{\mathscr{L}}_k \cap \bar{\mathscr{L}}_{k'} \neq \emptyset,\,
    \|\mathbf{p}_k-\mathbf{p}_{k'}\| \leq d_{\mathrm{th}}
    \right\},
\end{equation}}
where $\mathbf{p}_k$ is the position of user $k$ and $d_{\mathrm{th}}$ is a
distance threshold. The corresponding user $k$'s local set is
\(
    \mathscr{Q}_k
    \triangleq
    \{k\}\cup \mathscr{N}_k .
\)
This construction captures users that are geographically close and can be served
through overlapping AP choices, and are therefore expected to have the strongest
mutual impact during $\mathscr{L}$ updates. 
We model the $\mathscr{L}$ update as a {\it local altruistic game}, where each user
selects an action from $\mathscr{A}_k$ while accounting for the performance of
its local neighborhood. Let
$\mathbf{a}=(a_1,\ldots,a_K)$ denote the {\it association action profile}, where
$a_k=\mathscr{L}_k$ is the serving AP set selected for user $k$. For a given
action profile $\mathbf{a}$, the local AP set affected by user $k$ is
\(
    \mathscr{L}_k^{\mathrm{loc}}(\mathbf{a})
    \triangleq
    \bigcup_{i\in\mathscr{Q}_k} a_i .
\)
Inserting \eqref{eq:PT} into \eqref{eq: Phi} and dropping the RIS power consumption (because it does
not affect the optimizer in the association step) the local altruistic utility of
user $k$ is then defined as
{\footnotesize
\begin{align}
\mathcal{U}_k^{\alpha^{(j)}}(\mathbf{a})
=&\ B\sum_{i\in\mathscr{Q}_k}\mathrm{SE}_i(\mathbf{a})
-\alpha^{(j)}
\Bigg[
\sum_{l\in\mathscr{L}_k^{\mathrm{loc}}(\mathbf{a})}
\!\!\big(P_{\mathrm{tx},l}(\mathbf{a})+P_c\delta_l(\mathbf{a})\big)
\nonumber\\[-0.5mm]
&\hspace{1.35cm}
+BE_p\sum_{i\in\mathscr{Q}_k}
|\mathscr{L}_i|\mathrm{SE}_i(\mathbf{a})
\Bigg].
\label{eq:U}
\end{align}}
The resulting strategic-form game is
{\footnotesize
\[
\mathbb{G}
=
\bigl(
\{1,\ldots,K\},
\{\mathscr{A}_k\}_{k=1}^{K},
\{\mathcal{U}_k^{\alpha}\}_{k=1}^{K}
\bigr).
\]}
\noindent\textbf{Theorem 2.}
Under the locality assumption induced by $\mathscr{Q}_k$, the proposed local
altruistic game $\mathbb{G}$ is an exact potential game with potential function
$\Phi_{\alpha}(\mathscr{L})$ defined in \eqref{eq: Phi}. Hence, it admits at least one pure Nash equilibrium.

\noindent\emph{Proof.}
Following the standard argument regarding exact potential game in~\cite{mondererGame,wei2022Game} $\Phi_{\alpha}$ is the potential function for $\mathbb{G}$. Since $\mathbb{G}$ has finitely many players and finite action sets, it has at least one pure Nash equilibrium.
\paragraph{Initialization of the action sets}
The game formulation above only requires finite action sets
$\{\mathscr{A}_k\}_{k=1}^{K}$ and is independent of how these sets are
constructed. In the numerical results,  we consider {\it three initialization rules}.
The {\it first rule} is a random AP serving set rule, where each user is assigned its admissible actions from a randomly selected AP set. The {\it second rule} is the strongest-singleton rule, where each user is initially associated with its strongest AP. The {\it third rule} is a pilot assignment-aware local pre-clustering rule, which uses the fixed pilot assignment from
Section~\ref{section-III} to construct an AP set before generating the
admissible actions.
For the {\it third} rule, let $\mathscr{B}_k$ denote the set of APs generated for user $k$. To keep the coordination local, each Primary AP $l$
uses the neighborhood
\(
\mathscr{M}_l \triangleq \{l\} \cup
\Big\{\text{indices of the }Q\text{ APs closest to AP }l\Big\},
\)
whose size is fixed as $|\mathscr{M}_l|=Q+1$. For user $k$, the serving set is formed within $\mathscr{M}_{l_k^\star}$ and always includes the Primary AP
$l_k^\star$. After assigning pilot $\boldsymbol{\psi}_{t_k}$, AP
$l_k^\star$ notifies the APs in $\mathscr{M}_{l_k^\star}$. Each AP
$l\in\mathscr{M}_{l_k^\star}$ then decides whether to include user $k$ in the
serving set while allowing at most one user per pilot at that AP. If pilot $t_k$
is not used by any current user in the user set of AP $l$, then AP $l$ is added to
$\mathscr{B}_k$. If AP $l$ already has a user $i$ on pilot $t_k$, then
AP $l$ keeps the user with the stronger estimated effective channel strength;
user $k$ replaces user $i$ only when
\(
\mathrm{tr}(\mathbf{R}_{\hat{u}_{lk}})
>
\mathrm{tr}(\mathbf{R}_{\hat{u}_{li}}).
\)
Otherwise, AP $l$ keeps user $i$ and user $k$ is not added at that AP.
The resulting initial serving set satisfies
$\mathscr{B}_k\subseteq\mathscr{M}_{l_k^\star}$ and
$l_k^\star\in\mathscr{B}_k$. When this initialization is used, the finite action
set $\mathscr{A}_k$ is generated from nonempty subsets of $\mathscr{B}_k$, with limits on the maximum subset size or the number of actions. Other
initialization rules generate different action sets without changing the game
formulation or the solution procedure.
\paragraph{Dinkelbach best-response solution}
To obtain a stable solution of the game, we use the Dinkelbach
best-response procedure summarized in Algorithm~\ref{alg:association_game}.
The method is inspired by the maximum non-neighbor-set-based concurrent spatial
adaptive play (MNSB-C-SAP) framework in~\cite{wei2022Game}. First, the user
neighborhood graph is used to construct a collection of non-neighbor update
sets $\{\mathscr{D}_r\}_{r=1}^{N_D}$ with $N_D$ being the number of non-neighbor user sets, where users in the same set can update
their actions concurrently, because they are not neighbors. For a fixed Dinkelbach parameter at iteration $j$th $\alpha^{(j)}$, each
selected user $k$ searches over its finite action set $\mathscr{A}_k$ and
computes a deterministic best response with respect to the local altruistic
utility in \eqref{eq:U}. The update is accepted only if the utility
improvement exceeds $\epsilon_{\mathrm{u}}$, which avoids insignificant changes
caused by numerical fluctuations. The fixed-$\alpha$ game is stopped when $\mathscr{L}$ converges. Then, $\alpha^{(j)}$ is updated from the
resulting $ \mathrm{SE}_k(\mathscr{L})$ and $P_{\mathrm{T}}(\mathscr{L})$. The procedure is repeated until $\alpha^{(j)}$ converges.
\paragraph{Complexity analysis}
The dominant computational cost of Algorithm~\ref{alg:association_game} comes from evaluating trial actions during the fixed-$\alpha$ best-response updates. Let $A_{\max}=\max_k|\mathscr{A}_k|$ denote the maximum number of admissible actions per user, and let
$D_{\max}=\max_r|\mathscr{D}_r|$ denote the maximum size of a non-neighbor
update set. In each inner game iteration, at most $D_{\max}$ users update
concurrently, and each of them evaluates at most $A_{\max}$ trial actions.
Hence, one inner iteration requires at most $D_{\max}A_{\max}$ utility
evaluations. If $\mathcal{C}_{\mathrm{eval}}$ denotes the cost of evaluating the closed-form SINR, SE, and power-consumption terms needed for one trial action, then the overall dominant complexity over $T_{\mathrm{D}}$ Dinkelbach iterations
and $T_{\mathrm{g}}$ inner game iterations is
\(
\mathcal{O}
\left(
T_{\mathrm{D}}T_{\mathrm{g}}D_{\max}A_{\max}
\mathcal{C}_{\mathrm{eval}}
\right).
\)
The neighbor graph and the non-neighbor update sets
$\{\mathscr{D}_r\}_{r=1}^{N_D}$ are constructed only once before the iterative updates, and their cost is therefore not multiplied by
$T_{\mathrm{D}}T_{\mathrm{g}}$.
{\footnotesize
\begin{algorithm}[H]
\footnotesize
\caption{Dinkelbach Best-Response Association}
\label{alg:association_game}
\begin{algorithmic}[1]
\Require Action sets $\{\mathscr{A}_k\}_{k=1}^{K}$, neighbor sets
$\{\mathscr{N}_k\}_{k=1}^{K}$, local sets
$\mathscr{Q}_k$, tolerances
$\epsilon_{\mathrm{D}},\epsilon_{\mathrm{stab}},\epsilon_{\mathrm{u}}$,
and iteration limits $T_{\mathrm{D}},T_{\mathrm{g}}$
\Ensure Final association profile $\mathbf{a}^{\star}$

\State Construct non-neighbor update sets
$\{\mathscr{D}_r\}_{r=1}^{N_D}$ from $\{\mathscr{N}_k\}_{k=1}^{K}$
\State Initialize $\alpha^{(0)}\gets0$ and choose an initial serving set
$\mathbf{a}^{(0)}$; set $\mathbf{a}^{\star}\gets\mathbf{a}^{(0)}$

\State \textbf{for} $j=0,1,\ldots,T_{\mathrm{D}}-1$ \textbf{do}
\State \quad Set $\alpha\gets\alpha^{(j)}$ and warm-start the fixed-$\alpha$
game from $\mathbf{a}^{\star}$
\State \quad Run stabilized concurrent best-response updates:
\State \quad\quad Select a non-neighbor set $\mathscr{D}_r$
\State \quad\quad For each $k\in\mathscr{D}_r$, compute
\[
a_k^{\mathrm{br}}
\gets
\arg\max_{a_k\in\mathscr{A}_k}
\mathcal{U}_k^{\alpha}(a_k,\mathbf{a}_{-k})
\]
\State \quad\quad Accept $a_k^{\mathrm{br}}$ only if it improves
$\mathcal{U}_k^{\alpha}$ by more than $\epsilon_{\mathrm{u}}$
\State \quad\quad Apply all accepted updates concurrently
\State \quad until the $\mathscr{L}$ or $\Phi_{\alpha}(\mathbf{a})$ is stable within
$\epsilon_{\mathrm{stab}}$
\State \quad Set $\mathbf{a}^{\star}$ to the best profile found according to
$\Phi_{\alpha}(\mathbf{a})$
\State \quad Update
\[
\alpha^{(j+1)}
\gets
\frac{B\sum_{k=1}^{K}\mathrm{SE}_k(\mathbf{a}^{\star})}
{P_{\mathrm{T}}(\mathbf{a}^{\star})}
\]
\State \quad \textbf{stop if}
\[
\dfrac{|\alpha^{(j+1)}-\alpha^{(j)}|}
{\max\{|\alpha^{(j+1)}|,|\alpha^{(j)}|,\epsilon\}}
\leq\epsilon_{\mathrm{D}}
\]
\State \Return $\mathbf{a}^{\star}$
\end{algorithmic}
\end{algorithm}}
\subsection{Solving $\mathcal{P}_2$ in \eqref{eq:P2}}\label{section-IV-B}
We solve $\mathcal{P}_2$ in \eqref{eq:P2} at $i$th AO iteration by fixing the AP-user association $\mathscr{L}=\mathscr{L}^{(i+1)}$.
Since $\mathscr{L}$ is fixed, the AP activity indicators $\delta_l$ are fixed as well. 
To address $\mathcal{P}2$, we introduce the change of variables $\rho_{lk}\triangleq \sqrt{\eta_{lk}}$, for $l\in\mathscr{L}_k$, which removes the square-root terms from the SINR expression. Let $\boldsymbol{\rho}\triangleq\{\rho_{lk}\}_{l=1,k=1}^{L,K}$. The resulting equivalent reformulation of $\mathcal{P}_2$ is 
{\footnotesize
\begin{align}
&\underset{\{\rho_{lk}\}}{\operatorname{maximize}}
\quad
 \mathrm{EE}(\boldsymbol{\rho})
\label{eq:pa_problem}\\
\operatorname{s.t.}\quad
& (\mathcal{C}_1^{'}): \ \sum_{k\in\mathscr{K}_l} \rho_{lk}^{2} \leq \varrho_{\max},
\qquad l=1,\ldots,L,
 \nonumber\\
& (\mathcal{C}_2^{'}): \ \rho_{lk}\geq 0,
\qquad l\in\mathscr{L}_k,\quad k=1,\ldots,K
 \nonumber\\
& (\mathcal{C}_3^{'}): \ \gamma_k(\boldsymbol{\rho})\geq \Gamma_k^{\min},
\qquad k=1,\ldots,K. \nonumber
\end{align}}
We tackle \eqref{eq:pa_problem} using SCA. The following lemma gives the structure needed to construct the convex approximation.

\noindent\textbf{Lemma 4.}
For a fixed  $\mathscr{L}$, the desired-signal term
$d_k(\boldsymbol{\rho})$ in \eqref{gamma_k} is affine in $\boldsymbol{\rho}$,
whereas the denominator term $\Psi_k(\boldsymbol{\rho})$ is a convex quadratic
function of $\boldsymbol{\rho}$. The proof follows directly from the structure of \eqref{gamma_k} and is omitted due to space limitations.
We apply Dinkelbach's method to handle the fractional EE objective. For a fixed
Dinkelbach parameter $\alpha^{(j)}$ at iteration $j$, substituting $P_{\mathrm{T}}$ from \eqref{eq:PT} and dropping terms independent of $\boldsymbol{\rho}$ gives
{\footnotesize
\begin{align}
\underset{\{\rho_{lk}\}}{\operatorname{maximize}}
\quad
& \sum_{k=1}^{K} \omega_k^{(j)}\,
\mathrm{SE}_k(\boldsymbol{\rho})
-
\alpha^{(j)}
\frac{\tau_d}{\tau_c\varepsilon_{\mathrm{PA}}}
\sum_{l=1}^{L}\delta_l
\sum_{i\in\mathscr{K}_l}\rho_{li}^{2}
\label{eq:dinkelbach_weighted}\\
\operatorname{s.t.}\quad
& (\mathcal{C}_1^{'}), (\mathcal{C}_2^{'}), (\mathcal{C}_3^{'}),
\nonumber
\end{align}}
where
\(
\omega_k^{(j)}
\triangleq
B\Bigl(1-\alpha^{(j)} E_{\mathrm{p}}|\mathscr{L}_k|\Bigr).
\)
Next, we introduce an auxiliary variable $t_k$ for each user and define
\(
\mathcal{R}_k(t_k)
\triangleq
\frac{\tau_d}{\tau_c}\log_2(1+t_k).
\label{eq:Rk_def}
\)
Then \eqref{eq:dinkelbach_weighted} can be equivalently written as
{\footnotesize
\begin{align}
\underset{\{\rho_{lk}\},\{t_k\}}{\operatorname{maximize}}
\quad
& \sum_{k=1}^{K}\omega_k^{(j)}\mathcal{R}_k(t_k)
-
\alpha^{(j)}
\frac{\tau_d}{\tau_c\varepsilon_{\mathrm{PA}}}
\sum_{l=1}^{L}\delta_l
\sum_{i\in\mathscr{K}_l}\rho_{li}^{2}
\label{eq:dinkelbach_epigraph}\\
\operatorname{s.t.}\quad
& (\mathcal{C}_1^{'}),\ (\mathcal{C}_2^{'}),
\nonumber \\
 (\mathcal{C}_4)&: \ t_k\leq \gamma_k(\boldsymbol{\rho}),\ (\mathcal{C}_3^{''}): \  t_k\geq \Gamma_k^{\min}
\quad k=1,\ldots,K
 \nonumber.
\end{align}}

The nonconvexity of ($\mathcal{C}_4$) comes from the fractional SINR term.
At $n$th SCA iteration, let $\boldsymbol{\rho}^{(n)}$ be the current feasible point and define
\(
\bar d_k \triangleq d_k(\boldsymbol{\rho}^{(n)}),
\qquad
\bar \Psi_k \triangleq \Psi_k(\boldsymbol{\rho}^{(n)}).
\)
Since $d^2/\Psi$ is convex in $(d,\Psi)$ for $\Psi>0$, its first-order lower
bound around $\boldsymbol{\rho}^{(n)}$ is
{\footnotesize
\begin{align}
\underline{\gamma}_k(\boldsymbol{\rho};\boldsymbol{\rho}^{(n)})
&=
\frac{\bar d_k^2}{\bar\Psi_k}
+
\frac{2\bar d_k}{\bar\Psi_k}
\bigl(d_k(\boldsymbol{\rho})-\bar d_k\bigr)
-
\frac{\bar d_k^2}{\bar\Psi_k^2}
\bigl(\Psi_k(\boldsymbol{\rho})-\bar\Psi_k\bigr).
\label{eq:gamma_lower_bound}
\end{align}}
By Lemma~4, $d_k(\boldsymbol{\rho})$ is affine and
$\Psi_k(\boldsymbol{\rho})$ is convex. Hence,
$\underline{\gamma}_k(\boldsymbol{\rho};\boldsymbol{\rho}^{(n)})$ is concave in
$\boldsymbol{\rho}$, and ($\mathcal{C}_4$) is conservatively replaced by
\begin{equation}
(\mathcal{C}_4^{'}): \ t_k\leq
\underline{\gamma}_k(\boldsymbol{\rho};\boldsymbol{\rho}^{(n)}),
\qquad k=1,\ldots,K .
\label{eq:tk_gamma_approx} \nonumber
\end{equation}

The coefficient $\omega_k^{(j)}$ may be negative because of the fronthaul power term.
To keep the SCA objective concave, we define
\(
\mathcal{K}_+^{(j)}\triangleq\{k\mid \omega_k^{(j)}\geq 0\},
\qquad
\mathcal{K}_-^{(j)}\triangleq\{k\mid \omega_k^{(j)}<0\}.
\)
For $k\in\mathcal{K}_+^{(j)}$, the term
$\omega_k^{(j)}\mathcal{R}_k(t_k)$ is concave and is kept unchanged. For
$k\in\mathcal{K}_-^{(j)}$, this term is convex and is replaced by its affine lower
bound at $t_k^{(n)}$:
\(
\omega_k^{(j)}\mathcal{R}_k(t_k)
\geq\,
\omega_k^{(j)}\mathcal{R}_k(t_k^{(n)})
+
\omega_k^{(j)}\mathcal{R}_k'(t_k^{(n)})
(t_k-t_k^{(n)}),
\label{eq:neg_weight_lb}
\)
where
\(
\mathcal{R}_k'(t_k^{(n)})
=
\frac{\tau_d}{\tau_c\ln 2}\frac{1}{1+t_k^{(j)}}.
\label{eq:Rk_prime}
\)
Accordingly, at $n$th SCA iteration and $j$th Dinkelbach iteration, the following convex problem is solved:
{\footnotesize
\begin{align}
\underset{\{\rho_{lk}\},\{t_k\}}{\operatorname{maximize}}
\quad
&
\sum_{k\in\mathcal{K}_+^{(j)}}\omega_k^{(j)}\mathcal{R}_k(t_k)
\nonumber\\
&+
\sum_{k\in\mathcal{K}_-^{(j)}}
\Big[
\omega_k^{(j)}\mathcal{R}_k(t_k^{(n)})
+
\omega_k^{(j)}\mathcal{R}_k'(t_k^{(n)})
(t_k-t_k^{(n)})
\Big]
\nonumber\\
&-
\alpha^{(j)}
\frac{\tau_d}{\tau_c\varepsilon_{\mathrm{PA}}}
\sum_{l=1}^{L}\delta_l
\sum_{i\in\mathscr{K}_l}\rho_{li}^{2}
\label{eq:sca_obj}\\
\operatorname{s.t.}\quad
& (\mathcal{C}_1^{'}),\ (\mathcal{C}_2^{'}),\ (\mathcal{C}_3^{''}),\ (\mathcal{C}_4^{'}).
\nonumber
\end{align}}
The objective in \eqref{eq:sca_obj} is concave and all constraints are convex,
so each SCA subproblem is a convex program.
Starting from an initial feasible point that satisfies
($\mathcal{C}_1'$), ($\mathcal{C}_2'$), and ($\mathcal{C}_3''$), the SCA
procedure solves the convex approximation at each inner iteration and updates
the current point as
$\boldsymbol{\rho}^{(n+1)}\leftarrow\boldsymbol{\rho}^{\star}$, where
$\boldsymbol{\rho}^{\star}$ is the optimizer of the corresponding convex
subproblem. This process is repeated until the SCA convergence criterion is met.
At  $j$th Dinkelbach iteration, we set $\alpha=\alpha^{(j)}$. After the SCA
loop converges for this fixed value of $\alpha$, the Dinkelbach parameter is
updated according to
\(
\alpha^{(j+1)}
=
\frac{B\sum_{k=1}^{K}\mathrm{SE}_k(\boldsymbol{\rho}^{\star})}
{P_{\mathrm{T}}(\boldsymbol{\rho}^{\star})}.
\)
The outer loop terminates when the Dinkelbach residual falls below
$\epsilon_{\mathrm{D}}$. The overall Dinkelbach-SCA procedure is summarized in
Algorithm~\ref{alg:power_allocation}.
\begin{algorithm}[H]
\footnotesize
\caption{Dinkelbach-SCA Downlink Power Allocation}
\label{alg:power_allocation}
\begin{algorithmic}[1]
\Require FixedAP-user association $\mathscr{L}$, feasible initial point
$\boldsymbol{\rho}^{(0)}$, tolerances $\epsilon_{\mathrm{D}}$ and
$\epsilon_{\mathrm{SCA}}$, and iteration limits $T_{\mathrm{D}}$ and
$T_{\mathrm{SCA}}$
\Ensure Power coefficients $\boldsymbol{\eta}^{\star}$

\State Initialize $\alpha^{(0)}\gets 0$
\State \textbf{for} $j=0,1,\ldots,T_{\mathrm{D}}-1$ \textbf{do}
\State \quad Set $\alpha\gets\alpha^{(j)}$ and initialize the SCA loop from the latest feasible point
\State \quad Compute $\omega_k$, $\mathcal{K}_+$, and $\mathcal{K}_-$
\State \quad \textbf{repeat}
\State \quad\quad At SCA iteration $n$, compute $\bar d_k$ and $\bar\Psi_k$ for all users
\State \quad\quad Construct the SINR lower bound
$\underline{\gamma}_k(\boldsymbol{\rho};\boldsymbol{\rho}^{(n)})$ using \eqref{eq:gamma_lower_bound}
\State \quad\quad Solve the convex SCA problem in \eqref{eq:sca_obj}
\State \quad\quad Update the SCA point
$\boldsymbol{\rho}^{(n+1)}\gets\boldsymbol{\rho}^{\star}$
\State \quad \textbf{until} the SCA convergence criterion is satisfied or $n=T_{\mathrm{SCA}}$
\State \quad Update
\(
\alpha^{(j+1)}
\gets
\dfrac{B\sum_{k=1}^{K}\mathrm{SE}_k(\boldsymbol{\rho}^{\star})}
{P_{\mathrm{T}}(\boldsymbol{\rho}^{\star})}
\)
\State \quad \textbf{stop if}
\text{objective in }\eqref{eq:dinkelbach_weighted}
$\leq \epsilon_{\mathrm{D}}$

\State Set $\eta_{lk}^{\star}\gets(\rho_{lk}^{\star})^2$, for all $l\in\mathscr{L}_k$
\State \Return $\boldsymbol{\eta}^{\star}$
\end{algorithmic}
\end{algorithm}
\section{Numerical Results}\label{section-V}

We evaluate the proposed framework in a harsh propagation topology inspired by~\cite{vanchien}. The simulation area is a $1~\mathrm{km}\times1~\mathrm{km}$
square. $K=10$ users are uniformly dropped in a circular hotspot of radius
$60$ m centered at $(220,0)$ m, while the $L=35$ APs are randomly deployed in the
rectangular region $[-500,-120]\times[-250,250]$ m$^2$, outside the guard region
around the hotspot. Each AP is equipped with $M=4$ antennas. In the single-RIS
scenario, one RIS with $N_H=N_V=10$ elements, i.e., $N=100$, is placed on the
edge of the hotspot facing the AP region, with a $15$ m exclusion zone around the
RIS for user placement. The no-RIS scenario is obtained by disabling the RIS
while keeping the same AP-user geometry.
The AP, user, and RIS heights are $15$ m, $1.65$ m, and $30$ m, respectively. For a link of type
$x\in\{\mathrm{AU},\mathrm{AR},\mathrm{RU}\}$, corresponding to AP-user,
AP-RIS, and RIS-user links, respectively, the large-scale gain is modeled as
$
G_x(d)\,[\mathrm{dB}]
=
\ell_{0,x}-\ell_{1,x}\log_{10}(d/1\mathrm{m})+F_x,
$
where $F_x$ is the shadowing term. The AP-user coefficient $\beta_{lk}$ is generated using
$\ell_{0,\mathrm{AU}}=-34.53$, $\ell_{1,\mathrm{AU}}=42$, and
$F_{\mathrm{AU}}\sim\mathcal{N}(0,10^2)$ dB, with an additional $10$ dB loss on
the direct AP-user link, because of the harsh propagation environment. The AP-RIS coefficient $\hat{\beta}_{l}$ and RIS-user
coefficient $\tilde{\beta}_{k}$ are generated using
$\ell_{0,\mathrm{AR}}=\ell_{0,\mathrm{RU}}=-30.18$,
$\ell_{1,\mathrm{AR}}=\ell_{1,\mathrm{RU}}=26$, and
$F_{\mathrm{AR}},F_{\mathrm{RU}}\sim\mathcal{N}(0,4^2)$ dB.
The system bandwidth is $B=1$ MHz at operating frequency of $f_c=2$ GHz. The coherence block length is
$\tau_c=200$ symbols. All users transmit pilots with equal power $p_k=100$ mW. The
noise power is
$\sigma_{\mathrm{ul}}^2=\sigma_{\mathrm{dl}}^2=-107$ dBm. The
downlink transmit-power budget is $\varrho_{\max}=1$ W per AP. The parameters of
the power consumption model in \eqref{eq:PT} are
$\varepsilon_{\mathrm{PA}}=0.39$, $P_c=0.2$ W,
$P_{\mathrm{RIS}}=0.5$ W, and $E_{\mathrm{p}}=10^{-12}$ J/bit.
The APs employ ULAs with half-wavelength antenna spacing. The AP-side spatial
correlation matrix $\boldsymbol{\Delta}$ is generated using the Gaussian local
scattering model with angular standard deviation $15^\circ$. The RIS elements
are also separated by half a wavelength. Unless otherwise stated, the RIS is configured using a fixed equal-phase, i.e., $\vartheta_n=\pi/4$, $\forall n$, following~\cite{vanchien}. This setting is not optimized with respect to the channel realizations. Instead, it is used to isolate the impact of pilot assignment, AP-user association, and power allocation from a separate passive beamforming procedure. Hence, the RIS-assisted results should be interpreted as a fixed-RIS deployment benchmark rather than as an optimized RIS beamforming benchmark. Finally, the QoS target is set as $\Gamma_k^{\min}=\kappa\gamma_k^{\mathrm{eq}}$, where
$\gamma_k^{\mathrm{eq}}$ is the SINR of user $k$ under equal power allocation,
and $0\leq\kappa\leq1$ controls the QoS strictness.\\
\begin{figure}[t]
\centering
\subfloat[$\tau_p=K$]{
\includegraphics[width=0.85\columnwidth]{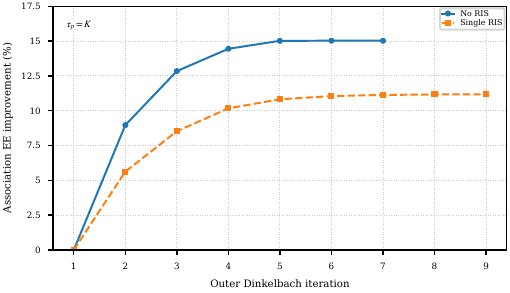}
\label{fig:assoc_conv_tauK}
}
\\[-0.5mm]
\subfloat[$\tau_p=K/2$]{
\includegraphics[width=0.85\columnwidth]{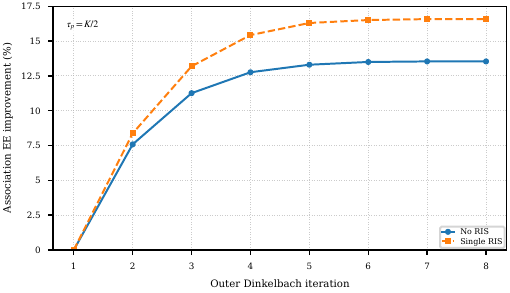}
\label{fig:assoc_conv_tauKhalf}
}
\caption{\footnotesize Convergence of the association game under random initialization for
(a) $\tau_p=K$ and (b) $\tau_p=K/2$. The vertical axis shows
$100(\mathrm{EE}^{(i)}-\mathrm{EE}^{(1)})/|\mathrm{EE}^{(1)}|$, averaged over
200 independent setups.}
\label{fig:assoc_convergence}
\end{figure}
Fig.~\ref{fig:assoc_convergence} shows the convergence of the association
stage when the initial serving AP sets are determined by the first rule in Section~\ref{section-IV-A}.
For both
pilot settings,  the EE improves consistently  and
the curves saturate within the displayed outer iterations. For $\tau_p=K$, the
final association gain is $15.03\%$ in no-RIS setting and $11.17\%$ with a single
RIS, while for $\tau_p=K/2$ the gains are $13.54\%$ and $16.58\%$,
respectively. The larger no-RIS gain for $\tau_p=K$ and the larger single-RIS gain for $\tau_p=K/2$ indicate that the benefit of association optimization depends on the pilot-reuse factor $f=K/\tau_p$. 
Under strong pilot contamination, i.e., $f=2$, the RIS changes not only the desired AP-user links but also the interference and pilot-contaminated links, making the serving AP set selection more influential in the RIS-assisted network.
\begin{table}[t]
\centering
\caption{\footnotesize Sensitivity of the association game to the initial AP serving sets.}
\label{tab:assoc_sensitivity}
\scriptsize
\setlength{\tabcolsep}{2.1pt}
\renewcommand{\arraystretch}{1.05}
\begin{tabular}{llccc ccc}
\toprule
\multirow{2}{*}{Pilot} &
\multirow{2}{*}{Initialization} &
\multicolumn{3}{c}{No RIS} &
\multicolumn{3}{c}{Single RIS} \\
\cmidrule(lr){3-5}\cmidrule(lr){6-8}
& & EE & Gain & APs/user & EE & Gain & APs/user \\
& & (Mbit/J) & (\%) & & (Mbit/J) & (\%) & \\
\midrule
$\tau_p=K$   & First rule & 0.122 & \best{15.03}  & 3 & 0.518 & 11.17 & 4 \\
$\tau_p=K$   & Second rule  & \best{0.173} & $-8.08$ & 2 & 0.500 & \best{12.35} & 3 \\
$\tau_p=K$   & Third rule   & 0.114 & 8.17   & 3 & \best{0.581} & 0.00  & 4 \\
\midrule
$\tau_p=K/2$ & First rule & 0.101 & \best{13.54}  & 3 & \best{0.163} & \best{16.58} & 3 \\
$\tau_p=K/2$ & Second rule  & \best{0.145} & $-7.69$ & 2 & 0.153 & 12.92 & 3 \\
$\tau_p=K/2$ & Third rule   & 0.093 & 9.76   & 3 & 0.154 & 3.45  & 4 \\
\bottomrule
\end{tabular}
\vspace{-0.0cm}
\end{table}
Assuming {\it equal power allocation}, Table~\ref{tab:assoc_sensitivity} evaluates the sensitivity of the association
stage to the initial serving AP sets, determined by the three initialization rules in Section~\ref{section-IV-A}. 
The EE column reports the EE value after the association stage converges,
the Gain column reports the relative improvement
with respect to the corresponding initial association, and the APs/user column reports the average size of a serving AP set per user. The results show that
the final association depends on the initialization, as expected for a discrete nonconvex problem. In the no-RIS case, the second rule gives the largest final EE for both pilot lengths, despite its negative relative gain, because it already starts from strong sparse serving AP sets. In the single-RIS case, the preferred initialization depends on the number of pilots: the third rule gives the largest final EE for $\tau_p=K$, whereas the first rule gives the largest final EE for $\tau_p=K/2$. The single-RIS cases also select larger serving AP sets on average, suggesting that the RIS changes the effective usefulness of AP-user links.
\begin{figure}[t]
\centering
\subfloat[$\tau_p=K$]{
\includegraphics[width=0.85\columnwidth]{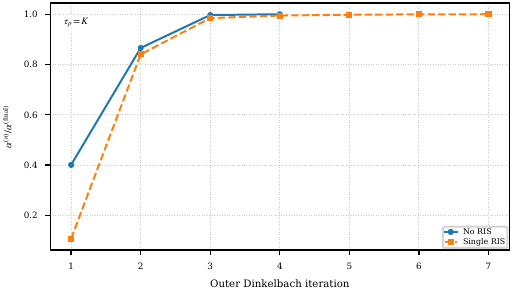}
\label{fig:power_conv_tauK}
}
\\[-0.5mm]
\subfloat[$\tau_p=K/2$]{
\includegraphics[width=0.85\columnwidth]{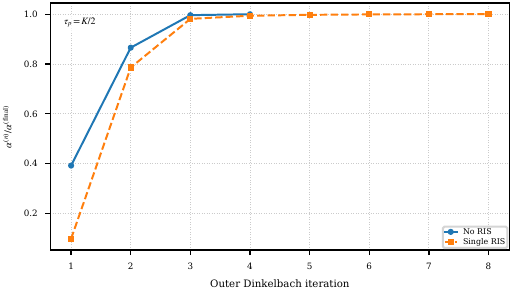}
\label{fig:power_conv_tauKhalf}
}
\caption{\footnotesize Convergence of the Dinkelbach-based power allocation stage for
(a) $\tau_p=K$ and (b) $\tau_p=K/2$. The vertical axis shows the normalized
Dinkelbach parameter $\alpha^{(j)}/\alpha^{(\mathrm{final})}$, averaged over
200 independent setups.}
\label{fig:power_convergence}
\end{figure}
Fig.~\ref{fig:power_convergence} shows the convergence behavior of the
Dinkelbach-based power allocation stage after the association update. The
Dinkelbach parameter $\alpha$ is updated from the achieved EE and equals the EE value at convergence. Therefore, the normalized trajectory
$\alpha^{(j)}/\alpha^{(\mathrm{final})}$ captures the progress of the power
optimizer toward its final EE value, rather than reporting a relative EE gain.
For both pilot settings, the curves increase rapidly and then saturate close to one, indicating that most of the progress is achieved within the displayed
outer Dinkelbach iterations. The similar behavior for $\tau_p=K$ and
$\tau_p=K/2$ is expected because both cases solve the same fractional
power-allocation problem; pilot reuse changes the SINR coefficients and the
final EE values, but not the overall structure of the Dinkelbach/SCA update.
The lower initial normalized value in the single-RIS case indicates that the initial feasible power point is farther from the final power-optimized
operating point, leaving more room for power reallocation.
\begin{table}[t]
\centering
\caption{\footnotesize Power-allocation performance after association optimization.}
\label{tab:power_results}
\scriptsize
\setlength{\tabcolsep}{1.4pt}
\renewcommand{\arraystretch}{1.05}
\resizebox{\columnwidth}{!}{
\begin{tabular}{llcccc cccc}
\toprule
\multirow{2}{*}{Pilot} &
\multirow{2}{*}{Initialization} &
\multicolumn{4}{c}{No RIS} &
\multicolumn{4}{c}{Single RIS} \\
\cmidrule(lr){3-6}\cmidrule(lr){7-10}
& & final EE & $\Delta$EE & sum SE &  $P_{\mathrm{T}}$
  & final EE & $\Delta$EE & sum SE & $P_{\mathrm{T}}$ \\
& & (Mbit/J) & (Mbit/J) & (Mbps) & (W)
  & (Mbit/J) & (Mbit/J) & (Mbps) & (W) \\
\midrule
$\tau_p=K$   & First rule & 0.369 & 0.247 & 4.985 & 20.63
                              & 5.042 & 4.524 & 6.677 & 1.33 \\
$\tau_p=K$   & Second rule  & 0.431 & 0.258 & 4.826 & 14.73
                              & 4.607 & 4.107 & 6.140 & 1.43 \\
$\tau_p=K$   & Third rule   & 0.396 & \best{0.282} & 4.971 & 17.71
                              & 5.654 & \best{5.073} & 7.426 & 1.40 \\
\midrule
$\tau_p=K/2$ & First rule & 0.307 & 0.206 & 4.349 & 20.63
                              & 1.854 & \best{1.691} & 4.321 & 3.67 \\
$\tau_p=K/2$ & Second rule  & 0.347 & 0.201 & 4.110 & 16.81
                              & 1.771 & 1.618 & 3.907 & 2.84 \\
$\tau_p=K/2$ & Third rule   & 0.315 & \best{0.222} & 4.256 & 20.50
                              & 1.776 & 1.623 & 4.204 & 3.88 \\
\bottomrule
\end{tabular}
}
\vspace{-0.6cm}
\end{table}
Table~\ref{tab:power_results} reports the final EE, EE improvement ($\Delta$EE), sum SE, and
total power consumption $P_{\mathrm{T}}$ in \eqref{eq:PT} after applying the power allocation stage to the
optimized serving AP sets. 
Here,
$\Delta \mathrm{EE}=$ final $\mathrm{EE}-\mathrm{EE}$ before optimization. 
Since the association stage can return different
serving AP sets under different initializations, we report all three
initialization rules to show how the full association-then-power optimization pipeline behaves under different  operating points.  
The results show that the power stage improves EE for all three initialization rules
and both pilot lengths. The improvement is mainly due to a substantial reduction in $P_{\mathrm{T}}$ while maintaining a comparable or higher sum SE. For example, with the first rule and $\tau_p=K$, the single-RIS case reaches EE $=5.042$ Mbit/J with sum SE $=6.677$ Mbps and only $P_{\mathrm{T}}=1.33$ W, while the no-RIS case reaches EE $=0.369$ Mbit/J with sum SE $=4.985$ Mbps and $P_{\mathrm{T}}=20.63$ W. Under strong pilot
contamination, i.e., $\tau_p=K/2$, the final EE decreases in both deployments, as expected from stronger pilot contamination. Nevertheless, the single-RIS case still achieves much higher EE than the no-RIS case, mainly because it requires substantially lower power for a similar sum-rate level.
\section{Conclusion}
\label{section-VI}
This paper studied energy-efficient resource allocation in a
RIS-assisted UC cell-free massive MIMO network under practical pilot
reuse. We first assigned pilots through a scalable Primary-AP-based procedure and then optimized the AP-user association and downlink power allocation using an alternating optimization framework. The association stage was formulated as a finite local altruistic game and solved through a Dinkelbach best-response procedure, while the power allocation stage was handled using a Dinkelbach-SCA method for fixed AP serving sets. Numerical results showed that the association game consistently improves EE from random initialization and that its final operating point depends on the initial serving AP sets, as expected from the discrete nonconvex nature of the problem. The results also showed that power allocation provides substantial EE gains mainly by reducing the consumed power while maintaining comparable or higher sum SE. Moreover, the impact of the RIS depends on the pilot-reuse factor, since the RIS changes both desired links and pilot-contaminated links. These observations highlight the importance of jointly considering pilot assignment, AP-user association, and power allocation in RIS-assisted cell-free networks. Future work will consider more robust pilot assignment schemes, joint RIS phase-shift optimization, multi-RIS deployments, and the extension of the framework to uplink data transmission.
\vspace{-1.4mm}
\bibliographystyle{IEEEbib}
\bibliography{References}

\begin{thebibliography}{10}

\bibitem{emilcellfreeBook}
{\"O}zlem~Tu{\u{g}}fe Demir, Emil Bj{\"o}rnson, and Luca Sanguinetti,
\newblock ``Foundations of user-centric cell-free massive {MIMO},''
\newblock {\em Foundations and Trends in Signal Processing}, vol. 14, no. 3-4, pp. 162--472, 2021.

\bibitem{direnzoRIS}
Marco Di~Renzo, Alessio Zappone, Merouane Debbah, Mohamed-Slim Alouini, Chau Yuen, Julien De~Rosny, and Sergei Tretyakov,
\newblock ``Smart radio environments empowered by reconfigurable intelligent surfaces: How it works, state of research, and the road ahead,''
\newblock {\em IEEE journal on selected areas in communications}, vol. 38, no. 11, pp. 2450--2525, 2020.

\bibitem{elyasi}
Masoud Elyasi and Azadeh Vosoughi,
\newblock ``Massive mimo over correlated fading channels: Multi-cell mmse processing, pilot assignment and power control,''
\newblock {\em IEEE Transactions on Wireless Communications}, vol. 25, pp. 30--46, 2026.

\bibitem{vanchien}
Trinh Van~Chien, Hien~Quoc Ngo, Symeon Chatzinotas, Marco Di~Renzo, and Bj{\"o}rn Ottersten,
\newblock ``Reconfigurable intelligent surface-assisted cell-free massive mimo systems over spatially-correlated channels,''
\newblock {\em IEEE Transactions on Wireless Communications}, vol. 21, no. 7, pp. 5106--5128, 2021.

\bibitem{nianjin2023energy}
Si-Nian Jin, Dian-Wu Yue, Yi-Ling Chen, and Qing Hu,
\newblock ``Energy efficiency maximization in irs-aided cell-free massive mimo system,''
\newblock {\em IEEE wireless communications letters}, vol. 12, no. 10, pp. 1652--1656, 2023.

\bibitem{wei2022Game}
Chen Wei, Kui Xu, Xiaochen Xia, Qiao Su, Maiying Shen, Wei Xie, and Chunguo Li,
\newblock ``User-centric access point selection in cell-free massive mimo systems: A game-theoretic approach,''
\newblock {\em IEEE Communications Letters}, vol. 26, no. 9, pp. 2225--2229, 2022.

\bibitem{wei2025game}
Chen Wei, Hui Tian, Kui Xu, Xiaochen Xia, Wei Xie, and Chunguo Li,
\newblock ``A game-theoretic approach for user-centric ap selection in cell-free massive mimo under dynamic user demand environment,''
\newblock {\em IEEE Wireless Communications Letters}, vol. 14, no. 3, pp. 876--880, 2025.

\bibitem{shi2026marl}
Enyu Shi, Yiyang Zhu, Jiayi Zhang, Ziheng Liu, Chau Yuen, Derrick Wing~Kwan Ng, Marco Di~Renzo, and Bo~Ai,
\newblock ``Joint precoding and ap selection for energy-efficient ris-aided cell-free massive mimo with multi-agent reinforcement learning,''
\newblock {\em IEEE Transactions on Wireless Communications}, vol. 25, pp. 14719--14733, 2026.

\bibitem{emilRIS}
Emil Bj{\"o}rnson and Luca Sanguinetti,
\newblock ``Rayleigh fading modeling and channel hardening for reconfigurable intelligent surfaces,''
\newblock {\em IEEE Wireless Communications Letters}, vol. 10, no. 4, pp. 830--834, 2020.

\bibitem{meICC}
Mohammad Ezaz and Azadeh Vosoughi,
\newblock ``When does ris benefit user-centric cell-free massive mimo?,''
\newblock in {\em ICC 2026-IEEE International Conference on Communications}. IEEE, 2026, pp. 1--6.

\bibitem{ngoenergy}
Hien~Quoc Ngo, Le-Nam Tran, Trung~Q Duong, Michail Matthaiou, and Erik~G Larsson,
\newblock ``On the total energy efficiency of cell-free massive mimo,''
\newblock {\em IEEE Transactions on Green Communications and Networking}, vol. 2, no. 1, pp. 25--39, 2017.

\bibitem{bjornsonPA}
Emil Bj{\"o}rnson and Luca Sanguinetti,
\newblock ``Scalable cell-free massive mimo systems,''
\newblock {\em IEEE Transactions on Communications}, vol. 68, no. 7, pp. 4247--4261, 2020.

\bibitem{razaviyaynAO}
M.~Razaviyayn, M.~Hong, and Z.-Q. Luo,
\newblock ``A unified convergence analysis of block successive minimization methods for nonsmooth optimization,''
\newblock {\em SIAM Journal on Optimization}, vol. 23, no. 2, pp. 1126--1153, 2013.

\bibitem{mondererGame}
Dov Monderer and Lloyd~S Shapley,
\newblock ``Potential games,''
\newblock {\em Games and economic behavior}, vol. 14, no. 1, pp. 124--143, 1996.

\end{thebibliography}
\end{document}